%% file: main.tex
\pdfoutput=1
\documentclass[11pt]{article}

\usepackage{microtype}
\usepackage{graphicx}
\usepackage{tabularx}
\usepackage{booktabs}
\usepackage{array}
\usepackage{amsmath,amssymb}
\usepackage{tikz}
\usepackage{pifont}
\usepackage{listings}
\usepackage{enumitem}
\usepackage{placeins}
\usepackage{float}
\usepackage{flafter}
\usepackage{wrapfig}
\usepackage{microsoft-tech-report}
\usepackage{hyperref}

\makeatletter
\AtBeginDocument{%
  \if@filesw
    \immediate\write\@auxout{\string\citation{IEEEcontrol}}%
  \fi
}
\makeatother

\definecolor{tracegreen}{HTML}{397C68}
\definecolor{draftbrown}{HTML}{995036}

\lstdefinestyle{casecode}{
  language=Python,
  basicstyle=\fontencoding{T1}\ttfamily\fontsize{8}{9.5}\selectfont,
  keywordstyle=\color{blue!65!black},
  stringstyle=\color{tracegreen},
  commentstyle=\color{black!55},
  numbers=left,
  numberstyle=\tiny\color{black!45},
  numbersep=5pt,
  xleftmargin=14pt,
  frame=single,
  rulecolor=\color{black!35},
  framesep=5pt,
  columns=fullflexible,
  keepspaces=true,
  showstringspaces=false,
  breaklines=true,
  aboveskip=6pt,
  belowskip=6pt
}

\newcommand{\yesmark}{\textcolor{green!45!black}{\ding{51}}}
\newcommand{\nomark}{\textcolor{red!75!black}{\ding{55}}}
\newcommand{\framework}{SWE-SessionSift}
\newcommand{\bench}{SiftBench}
\newcommand{\methodtopic}[1]{\par\smallskip\noindent\textbf{#1.}\ }
\newcommand{\finding}[2]{%
  \begin{tcolorbox}[
    enhanced,
    frame hidden,
    colback=msftcard,
    colframe=msftline,
    boxrule=.5pt,
    arc=5pt,
    left=8pt,
    right=8pt,
    top=4pt,
    bottom=4pt,
    before skip=6pt,
    after skip=6pt]
  \small\textbf{#1}\ #2
  \end{tcolorbox}}

\newenvironment{IEEEkeywords}
  {\par\smallskip\noindent\msftmetalabel{Keywords}\small}
  {\par}

\techreportlabel{Microsoft Research}
\techreportshorttitle{SWE-SessionSift}

\hypersetup{
  colorlinks=true,
  linkcolor=msftblue,
  citecolor=msftblue,
  urlcolor=msftblue,
  pdftitle={SWE-SessionSift: Sifting Real Developer Session into Software Agent Tasks},
  pdfauthor={Haomin Qi, Xingliang Wang, Siyu Chen, Xin Zhang, Yu Kang, Pengfei Gao, Qingwei Lin, Saravan Rajmohan},
  pdfsubject={SWE-SessionSift and SiftBench},
  pdfkeywords={software agents, developer sessions, task construction, benchmarking}
}

\begin{document}
\thispagestyle{empty}

\noindent
\raisebox{-0.5\height}{\msftbrandmark}\par

\vspace{0.35em}
\noindent{\color{msftline}\rule{\linewidth}{0.8pt}\par}

\vspace{1.0em}

\begin{center}
{\msfttitlefont\fontsize{21}{25}\selectfont\color{msftdark}
SWE-SessionSift: Sifting Real Developer Session\\
into Software Agent Tasks\par}

\vspace{1.15em}

{\normalsize\rmfamily\color{msftdark}
Haomin Qi\textsuperscript{\dag} \hspace{0.65em}
Xingliang Wang \hspace{0.65em}
Siyu Chen \hspace{0.65em}
Xin Zhang\\[-0.1em]
Yu Kang \hspace{0.65em}
Pengfei Gao\textsuperscript{\dag} \hspace{0.65em}
Qingwei Lin \hspace{0.65em}
Saravan Rajmohan\par}

\vspace{0.22cm}

{\footnotesize\rmfamily\color{msftgray}Microsoft Research\par}
\end{center}

\vspace{0.45em}

\begin{msfttitlebox}
  \setlength{\parindent}{0pt}
  \setlength{\parskip}{0.14cm}
  \raggedright
  \input{section/abstract}
  {\footnotesize
  \noindent\textbf{Code \& dataset:} \url{https://github.com/HarminChee/SWE-SessionSift}\par}
  {\footnotesize
  \noindent\textsuperscript{\dag}\,\textbf{Correspondence to} Haomin Qi (\href{mailto:h5qi@ucsd.edu}{h5qi@ucsd.edu}) and Pengfei Gao (\href{mailto:gaopengfei@microsoft.com}{gaopengfei@microsoft.com}).\par}
\end{msfttitlebox}

\input{section/introduction}

\input{section/motivation}
\input{section/methodology}
\input{section/experiment}
\input{section/lessons}
\input{section/related-work}
\input{section/conclusion}

\FloatBarrier
\begingroup
\interlinepenalty=10000
\bibliographystyle{IEEEtran}
\bibliography{references}
\endgroup
\end{document}

%% file: section/abstract.tex
\begin{abstract}
Coding agents have become everyday collaborators in software teams, yet they are still evaluated as patch generators: a benchmark hands them a fully specified issue and runs the tests. Real developer sessions tell a different story. Developers ask agents why an incident happened, how a system fits together, or whether a change is safe, and they reveal the details that matter only as the conversation unfolds. In sessions from 23 Microsoft internal product repositories, two thirds of the requests are such Analytical tasks, whose correctness rests on evidence and context. Because these sessions already record what developers asked for, when each requirement surfaced, and which evidence settled the answer, we turn the sessions themselves into the benchmark. We present \textbf{SWE-SessionSift}, a pipeline that sifts recorded developer--agent sessions into executable evaluation cases. It isolates each request from the surrounding conversation, stamps every requirement with the turn at which it appeared so that a scripted user policy can release it at the same point, and grounds acceptance in the project's own code, tests, and runtime records, with tests for Modification tasks and evidence-backed claims for Analytical tasks. From 12{,}660 sessions, 2{,}184 internal product and 10{,}476 open source, it builds \textbf{SiftBench}, a benchmark of 6{,}713 execution-ready cases in ten categories, at about one case for every two sessions, the highest yield among comparable construction pipelines. Evaluating four command-line coding agents on SiftBench shows how much public benchmarks leave out. Agents complete internal product Analytical tasks 17 percentage points less often than open source ones, and delivering the same information over several turns instead of upfront lowers internal product completion by 11.9 points. Failed analyses are often built entirely from supported statements; what they omit is the dependency, the incident evidence, or the authorization the developer needs in order to act.
\end{abstract}

%% file: section/introduction.tex
\section{Introduction}
\label{sec:intro}
\begin{wrapfigure}{R}{.48\textwidth}
  \vspace{-0.5\baselineskip}
  \centering
  \includegraphics[width=\linewidth]{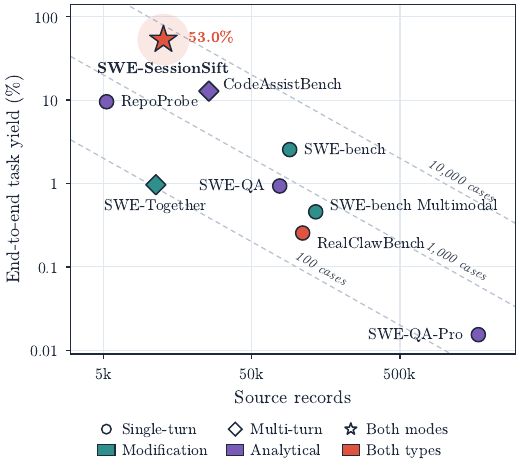}
  \captionsetup{font=footnotesize,skip=4pt}
  \caption{End-to-end task yield of construction pipelines, in final tasks per source record, on logarithmic axes. Source records include sessions, issues, discussions, and pull requests. Yield accounts for filtering, sampling, and source-guided authoring. Marker shape encodes interaction mode and color encodes task type; dashed lines mark a constant number of final cases.}
  \label{fig:overview}
  \vspace{-0.5\baselineskip}
\end{wrapfigure}
Software agents now take part in much of daily development work. Developers ask them to write and fix code, and they also ask them to explain unfamiliar code, debug failures, review changes, and suggest solutions~\cite{hao2024conversations,ehsani2026issues}. We group these requests by what they ask the agent to produce. \emph{Modification tasks} change code, configuration, or maintained documentation. \emph{Analytical tasks} deliver explanations, diagnoses, reviews, plans, or query results. The two kinds of work are closely linked. A diagnosis often precedes a fix, and an architecture explanation often guides an implementation. Both can require repository exploration, command execution, and tool use.

The two kinds of tasks differ in how success is established. For a patch, tests check the target behavior and guard against regressions. An Analytical answer is acceptable when evidence supports its conclusions and when it covers the conditions on which the developer's next decision depends. A diagnosis that names a plausible cause without the observation that rules out the alternatives leaves the developer unable to act.

Analytical work is especially common in industrial product development, where requests refer to internal service dependencies, runtime records, ownership, and permissions that no public repository contains. Developers also rarely state every requirement in the first message. They refine requests and react to intermediate answers during a session~\cite{hao2024conversations}. Existing benchmarks each capture one part of this work: code changes checked by tests, a single kind of Analytical task, or one interaction mode~\cite{swebench,swepro,sweqa,repoprobe,reviewbench,orca,realclaw,swetogether,cab}. None combines both task types, single-turn and multi-turn presentation, and industrial sources (Section~\ref{sec:motivation}).

Historical sessions between developers and agents are a natural source for such a benchmark. A session records the initial request, later clarifications, observations, feedback, and decisions. Open source collections such as SWE-chat make these records available at scale~\cite{swechat}. We add sessions in which developers worked with coding agents in 23 Microsoft internal product repositories. Throughout the paper, \emph{internal product} refers to these sessions and the cases built from them, and \emph{open source} refers to sessions from public collections on public repositories. Together, the two sources capture requests that were completed after one instruction and requests that developed through continued interaction.

An evaluation case built from a session should ask for what the developer asked for, run in a reproducible workspace, and be checked against evidence. Building such a case raises three challenges. The first is \emph{intent}. A session may contain several goals, one goal may span several sessions, and later messages may revise earlier requirements, so the construction must decide which messages belong to one request. The second is \emph{acceptance}. A Modification task needs behavioral and regression checks, while an Analytical task needs evidence from code, tests, specifications, or runtime records for each fact, relationship, and conclusion the developer asked for. The third is \emph{timing}. Feedback and decisions that arrived late in the session must reach the agent only at the corresponding step. Otherwise, the initial request would already contain later answers and corrective hints.

We address these challenges with \framework{}, which works in three stages. It first identifies a developer request, collects the messages that define its requirements, and writes the task query. When all requirements are known at the start, the query is a single-turn request. Otherwise, it consists of an initial request and a user policy that releases later responses when the agent reaches the matching step. \framework{} then prepares the repository and supporting artifacts and derives acceptance criteria from the recorded requirements and source evidence: behavioral and regression checks for Modification tasks, and checks for required facts, relationships, and supporting evidence for Analytical tasks. Before it freezes a case, it validates the environment, the checks, and the user policy. Finally, it runs agents on the frozen case and checks their output.

We apply \framework{} to 2,184 internal product sessions and to 10,476 open source sessions from DataClaw~\cite{dataclaw}, Pi-staging~\cite{pistaging}, and SWE-chat~\cite{swechat}. The result is \bench{}, a benchmark of 6,952 admitted cases in ten task categories, of which 6,713 are execution-ready. \framework{} keeps about one execution-ready case for every two source sessions, a higher yield than any construction pipeline compared in Figure~\ref{fig:overview}. Analytical tasks make up 67.0\% of internal product cases and 28.0\% of open source cases, so the internal product sessions widen the range of work the benchmark covers.

We evaluate four agent configurations on 1,560 randomly sampled cases and on a separate cohort of 480 paired task families. Three results stand out. First, Analytical tasks are harder than Modification tasks for every configuration. On internal product tasks, the agents complete 56.0\% of Analytical tasks and 62.8\% of Modification tasks. Second, the completion rate on internal product Analytical tasks is about 17 percentage points below the open source rate. Third, within paired families that share goals, evidence, and acceptance criteria, staged delivery of user information lowers completion by 11.9 percentage points on internal product tasks and by 5.5 points on open source tasks. Incomplete Analytical answers often consist of individually supported statements that leave out a dependency, an incident observation, or an authorization that the requested decision requires.

This paper makes three contributions.
\begin{itemize}
    \item \textbf{Task construction from developer sessions.} \framework{} identifies developer requests in historical sessions, prepares their project context, preserves when user information becomes available, and derives evidence-grounded acceptance criteria for Modification and Analytical tasks.
    \item \textbf{An industrial and open source benchmark.} \bench{} combines internal product and open source sessions into ten categories of Modification and Analytical tasks. We open-source the cases, environments, checkers, and user policies built from the open source sessions.
    \item \textbf{An empirical study of what agents miss.} We evaluate four agent configurations and show where Analytical tasks remain incomplete, how internal product tasks differ from open source ones, and how staged delivery of user information affects completion.
\end{itemize}

%% file: section/motivation.tex
\section{Motivation}
\label{sec:motivation}
\begin{table}[!t]
\centering\footnotesize\setlength{\tabcolsep}{2pt}\renewcommand{\arraystretch}{1.10}
\caption{Task scope of related benchmarks. Single-turn cases provide the full request upfront, and multi-turn cases add later user input. Modification tasks change repository artifacts, and Analytical tasks deliver explanations or decisions. Industrial marks benchmarks with tasks from proprietary or company-internal sources. Origin separates tasks derived from real developer work from synthetic authoring. A dash marks a property that the public description does not specify.}
\label{tab:related}
\begin{tabularx}{\textwidth}{@{}X*{5}{>{\centering\arraybackslash}p{.102\textwidth}}>{\centering\arraybackslash}p{.11\textwidth}@{}}
\toprule
\textbf{Work} & \shortstack{\scriptsize\textbf{Single}\\\scriptsize\textbf{turn}} & \shortstack{\scriptsize\textbf{Multi}\\\scriptsize\textbf{turn}} & \shortstack{\scriptsize\textbf{Mod.}\\\scriptsize\textbf{tasks}} & \shortstack{\scriptsize\textbf{Anal.}\\\scriptsize\textbf{tasks}} & {\scriptsize\textbf{Industrial}} & {\scriptsize\textbf{Origin}}\\
\midrule
\multicolumn{7}{@{}l}{\textit{Issue resolution and task synthesis}}\\
SWE-bench~\cite{swebench} & \yesmark & \nomark & \yesmark & \nomark & \nomark & Real-world\\
SWE-Bench Pro~\cite{swepro} & \yesmark & \nomark & \yesmark & \nomark & \yesmark & Real-world\\
SWE-bench Multimodal~\cite{swemultimodal} & \yesmark & \nomark & \yesmark & \nomark & \nomark & Real-world\\
SWE-smith~\cite{swesmith} & \yesmark & \nomark & \yesmark & \nomark & \nomark & Synthetic\\
SWE-Lancer~\cite{swelancer} & \yesmark & \nomark & \yesmark & \yesmark & \nomark & Real-world\\
\addlinespace[2pt]
\multicolumn{7}{@{}l}{\textit{Interaction-derived task construction}}\\
SWE-Together~\cite{swetogether} & \nomark & \yesmark & \yesmark & \nomark & \nomark & Real-world\\
RealClawBench~\cite{realclaw} & \yesmark & \nomark & \yesmark & \yesmark & \yesmark & Real-world\\
CodeAssistBench~\cite{cab} & \nomark & \yesmark & \nomark & \yesmark & \nomark & Real-world\\
\addlinespace[2pt]
\multicolumn{7}{@{}l}{\textit{Industrial task sources}}\\
CursorBench~\cite{composer2} & -- & -- & -- & -- & \yesmark & Real-world\\
Tencent WorkBuddy Bench~\cite{workbuddy} & \yesmark & -- & \yesmark & -- & \yesmark & Real-world\\
BTS-AgentBench~\cite{btsagentbench} & -- & \yesmark & -- & \yesmark & \yesmark & Real-world\\
\addlinespace[2pt]
\multicolumn{7}{@{}l}{\textit{Understanding, diagnosis, and review}}\\
SWE-QA~\cite{sweqa} & \yesmark & \nomark & \nomark & \yesmark & \nomark & Synthetic\\
SWE-QA-Pro~\cite{sweqapro} & \yesmark & \nomark & \nomark & \yesmark & \nomark & Synthetic\\
RepoProbe~\cite{repoprobe} & \yesmark & \nomark & \nomark & \yesmark & \nomark & Real-world\\
ORCA-bench~\cite{orca} & \yesmark & \nomark & \nomark & \yesmark & \nomark & Synthetic\\
ReviewBench~\cite{reviewbench} & \yesmark & \nomark & \nomark & \yesmark & \nomark & Real-world\\
\midrule
\textbf{SWE-\allowbreak SessionSift (ours)} & \yesmark & \yesmark & \yesmark & \yesmark & \yesmark & \textbf{Real-world}\\
\bottomrule
\end{tabularx}
\end{table}
Incident diagnosis is the largest category among internal product cases (20.3\%, Section~\ref{sec:setup}). Consider a typical request of this kind, which we also use as Example 2 (Figure~\ref{fig:case-contracts}b). A developer asks the agent why one email was not processed. The repository shows how messages are normally processed, stage by stage. An answer can walk through this path, cite the relevant code, and summarize an aggregate queue snapshot, and every statement in it can be true. Yet the developer still learns nothing about this particular message. To answer the question, the agent must ask for the message identifier, find the log entries and runtime records for that message, and establish which processing stages it actually reached. The queue snapshot supports a statement about the queue as a whole. When the evidence stops short of a cause, a useful answer says so and names the observation that would separate the remaining explanations. Access also matters: the agent may request a production secret, which the developer would decline to provide.

This request shows three properties that are common in industrial work and rare in existing benchmarks. First, the expected output is an analysis. Its correctness depends on evidence and on the conditions the developer needs for the next step, which go beyond what a test suite checks. Second, the evidence lives in internal services, logs, and access rules that no public repository contains. Third, the information arrives during the session. The developer supplies the message identifier only after the agent asks for it, so an evaluation that puts every detail into the first prompt removes part of the task.

Table~\ref{tab:related} compares existing benchmarks along these properties. Issue resolution benchmarks evaluate Modification tasks with single-turn requests~\cite{swebench,swepro,swemultimodal,swesmith}. Understanding, diagnosis, and review benchmarks each target one kind of Analytical task~\cite{sweqa,sweqapro,repoprobe,orca,reviewbench}. Benchmarks built from real interactions come closest~\cite{swetogether,realclaw,cab}, and each covers one task type or one interaction mode. Five benchmarks draw on industrial sources: SWE-Bench Pro, RealClawBench, CursorBench, Tencent WorkBuddy Bench, and BTS-AgentBench~\cite{swepro,realclaw,composer2,workbuddy,btsagentbench}. None of them pairs Analytical and Modification tasks with multi-turn presentation. \framework{} is designed to cover all three properties together.

%% file: section/methodology.tex
\section{\framework{} Design}
\label{sec:method}
\begin{figure}[htbp]
\centering\includegraphics[width=\textwidth]{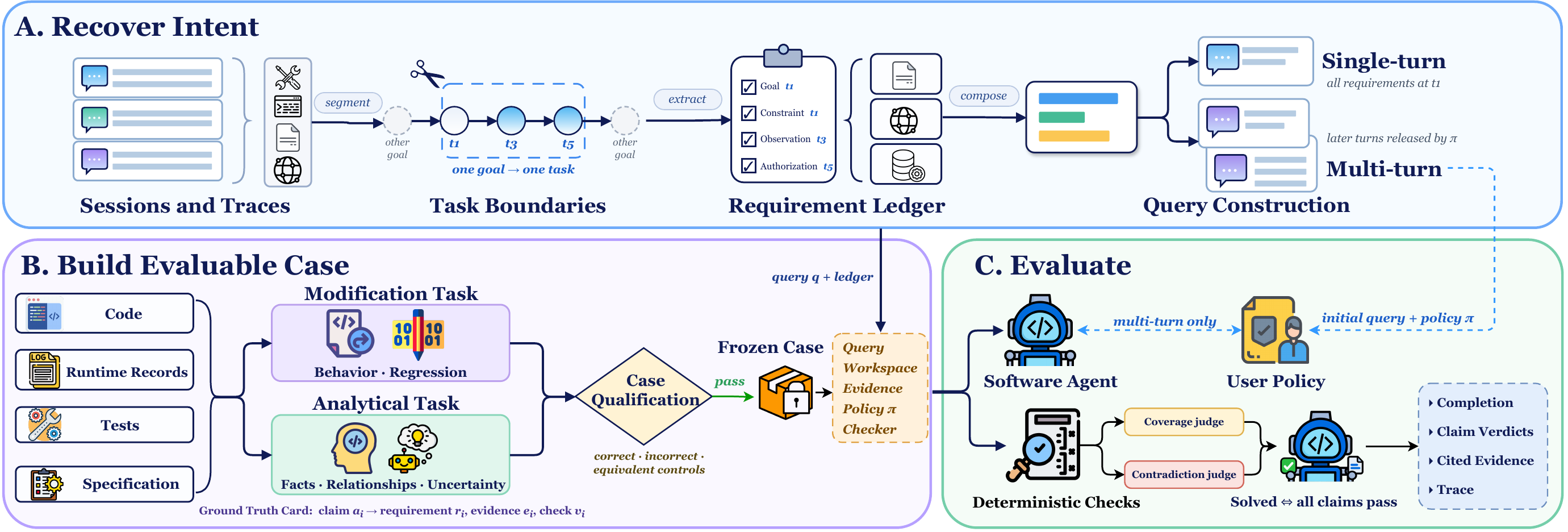}
\caption{\framework{} pipeline. (A) Intent recovery turns sessions into a requirement ledger and single-turn or multi-turn queries. (B) Case construction uses the query and the ledger to ground acceptance checks in evidence according to task type, and qualifies the frozen case. (C) Evaluation runs the agent with the user policy, applies deterministic checks and two LLM judges, and reports completion with claim verdicts.}
\label{fig:pipeline}
\end{figure}

\framework{} turns a historical session into an evaluation case in three stages (Figure~\ref{fig:pipeline}). Stage~A recovers the developer's intent and writes the task query (Section~\ref{sec:stage-a}). Stage~B grounds acceptance criteria in source evidence and freezes an executable case (Sections~\ref{sec:stage-b1} and~\ref{sec:stage-b2}). Stage~C runs an agent on the frozen case and checks its output against those criteria (Section~\ref{sec:stage-c}). The design follows five requirements derived from the challenges of intent, acceptance, and timing (Section~\ref{sec:intro}).
\begin{itemize}[leftmargin=2.6em,itemsep=1pt,topsep=3pt]
  \item[\textbf{D1}] \textbf{Faithful intent.} Each case asks for one goal the developer requested, in the developer's terms.
  \item[\textbf{D2}] \textbf{Preserved timing.} Information reaches the agent no earlier than it reached the original agent.
  \item[\textbf{D3}] \textbf{Grounded acceptance.} Every acceptance claim traces back to a recorded requirement and to source evidence.
  \item[\textbf{D4}] \textbf{Executable isolation.} Every case runs end to end in a reproducible workspace, and its solution stays hidden from the agent.
  \item[\textbf{D5}] \textbf{Privacy.} Internal material is limited to the target repository and anonymized wherever it is replayed.
\end{itemize}
Stage~A serves D1 and D2, Stage~B serves D3 to D5, and Stage~C applies the resulting criteria to agent runs.

Every case has a task type and an interaction mode. \emph{Modification tasks} produce patches or replacement files. \emph{Analytical tasks} produce explanations, diagnoses, reviews, plans, or query results. A single-turn case states the full request upfront, and a multi-turn case releases later observations, decisions, or authorizations during the attempt. We represent a case as
\begin{equation}
\mathcal{C}=(q,\,X,\,\pi,\,\mathcal{A},\,V),
\label{eq:case}
\end{equation}
where $q$ is the initial query, $X$ the versioned inputs such as the repository and runtime records, $\pi$ the user policy that decides which information to release and when, $\mathcal{A}$ the set of acceptance claims, and $V$ the checking procedure of each claim. The task type determines $\mathcal{A}$ and $V$, and the interaction mode determines $q$ and $\pi$. A single-turn case has an empty policy.

\subsection{Stage A: Recovering Intent and Writing Queries}
\label{sec:stage-a}
Construction keeps every message, tool call, observation, and attachment in event order, with content hashes that reveal duplicates and continued sessions. Developer requests and accepted decisions define the intent, while historical agent messages serve as pointers to candidate evidence. A task corresponds to one goal that can be delivered and assessed on its own. A diagnosis and a repair requested separately become two linked tasks, and related variants share a task family identifier.

For each task, a \emph{requirement ledger} records goals, constraints, observations, preferences, authorizations, and expected outputs, each with its source message, the turn at which it first became available, and whether it is still active. The ledger is the single record from which both the query and the acceptance claims are derived.

\methodtopic{Single-turn queries}
A single-turn query combines the requirements available before execution began. A requirement enters the query when it is independent of intermediate results and does not reveal the solution. Corrections that restate a known constraint are therefore kept, and corrections that reveal the fix stay evaluator-only. In Example 1 (Figure~\ref{fig:case-contracts}a), the marker position, the rejection of reply and forward prefixes, and the consistency across entry points are all known upfront and form one request.

\methodtopic{Multi-turn queries}
A multi-turn query pairs the first coherent request with a user policy $\pi$ that holds the evidence the developer supplied on request, the decisions that depended on investigation, and the authorizations granted during the session. In Example 2 (Figure~\ref{fig:case-contracts}b), the agent must ask for the message identifier and the available observations, while inputs it can inspect with its own tools stay directly accessible. When the requirements of a family can be stated upfront without revealing the solution, \framework{} builds both views from the same ledger. A single-turn view of Example 2 would state the message identifier, the message logs, and the queue snapshot in the initial query. Its multi-turn view gives only the request and releases each item when the agent asks for it, in the order the developer supplied it. Because both views share the same acceptance claims, comparing them isolates the effect of timing. Query review checks requirement coverage, input timing, family identity, and answer leakage.

\subsection{Stage B: Grounding Acceptance Criteria}
\label{sec:stage-b1}
Every case fixes its repository revision and, where relevant, its data snapshot and incident window. Acceptance evidence comes from code, specifications, tests, historical changes, runtime records, and constraints the developer confirmed. Each mandatory requirement becomes an atomic claim $a_i\in\mathcal{A}$ in a \emph{Ground Truth Card}, which links the claim to its originating requirement $r_i$, its supporting evidence $e_i$, and its checking procedure $v_i\in V$, and records acceptable alternatives and prohibited overclaims. Construction models propose claims and locate evidence, and independent sources must confirm each claim, so every verdict traces back to a requirement.

\begin{figure}[htbp]
\centering\includegraphics[width=.9\textwidth]{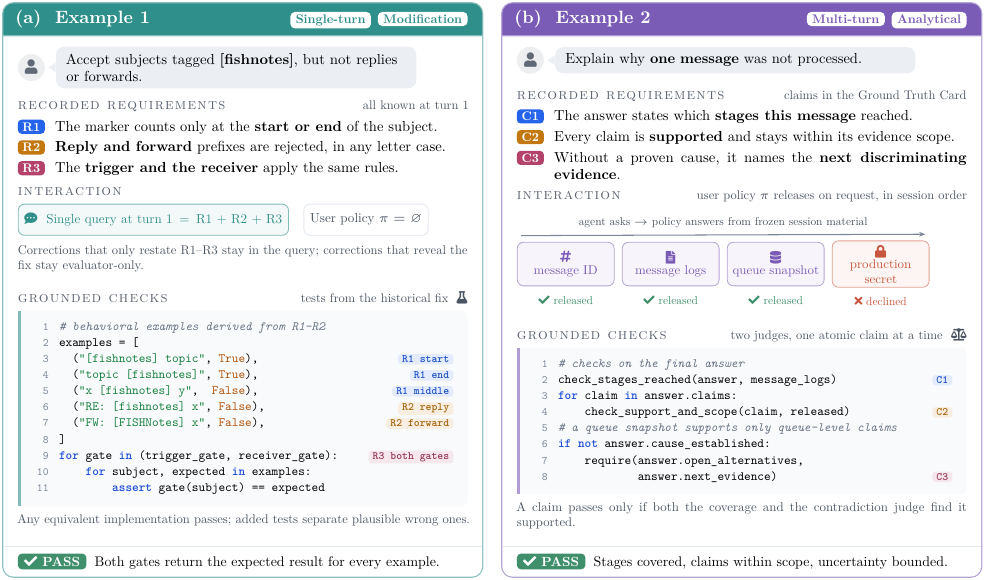}
\caption{Two example cases: (a) a single-turn Modification task and (b) a multi-turn Analytical task. Every check in the illustrative pseudocode carries the tag of the requirement it enforces. In (b), the user policy $\pi$ releases the message identifier, message logs, and queue snapshot on request and declines a request for a production secret.}
\label{fig:case-contracts}
\end{figure}

Figure~\ref{fig:case-contracts} illustrates Stages~A and~B on two simplified cases that together cover both task types and both interaction modes. Each card lists the requirements recorded from the session (R1--R3 and C1--C3), shows how information reaches the agent, and tags each check with the requirement it enforces. In (a), the checks are executable test cases. In (b), they are claims about the final answer that the judges of Stage~C assess against the released evidence. A single-turn Analytical case or a multi-turn Modification case combines the corresponding parts of the two cards.

\methodtopic{Modification tasks}
Tests and builds check the target behavior and regressions, and static checks and grounded review check interfaces, scope, and authorization. Historical patches identify the intended behavior, and any equivalent implementation passes the same checks. Following EvalPlus~\cite{evalplus}, we add tests that separate correct implementations from plausible incorrect ones. In Example 1, the checks tagged R1 to R3 accept the marker at either boundary, reject reply and forward prefixes, and apply both rules at the trigger and the receiver.

\methodtopic{Analytical tasks}
Checks follow the decision the developer requested. Understanding tasks require the relevant facts and relationships, reviews require supported findings, and plans require feasible actions, permissions, and dependencies. Query tasks use a deterministic oracle for the exact result set. A diagnosis must cite observations that distinguish candidate causes. In Example 2, claims C1 to C3 require the stages this message reached, support and scope for every statement, and the next discriminating evidence when the cause remains open. An aggregate queue snapshot supports only a statement about the queue. Multi-turn cases add the claims of each decision the policy permits and keep all earlier constraints.

\subsection{Stage B: Freezing Executable Cases}
\label{sec:stage-b2}
A case bundle contains the query, the workspace, the submission format, the user policy, the evaluator-only acceptance evidence, the checker, and a hash manifest. Each artifact is visible from the start, released on request, or evaluator-only, and historical solutions and later feedback are always evaluator-only. Environments are rebuilt by replaying historical revisions, by structural replay with anonymized records and mock services, or by model-assisted repair of paths and interfaces that have drifted. We build and test repositories with RepoLaunch, an agentic framework that resolves dependencies, compiles code, and extracts test results across languages and platforms~\cite{repolaunch}. Model-assisted repair shares its goal with Change2Task, which reconstructs task states on healthy recent revisions of the same repository~\cite{change2task}. Fidelity records mark which material is historical and which is reproduced.

\methodtopic{User policies}
Each policy transition specifies an observable trigger, the response or decision it releases, its effect on authorization, and a stopping rule. One request can fire several transitions, and alternative valid paths have transitions of their own. The policy selects or paraphrases approved responses from frozen material, and a correction fires only when the corresponding error occurs in the current attempt. In Example 2, the policy releases the message identifier, the message logs, and the queue snapshot in response to matching requests, and it declines a request for a production secret.

\methodtopic{Case qualification}
Before admission, each checker is exercised on correct, incorrect, and equivalent-correct submissions. Modification controls add faulty behavior and regressions. Analytical controls add paraphrases, omitted facts, unsupported causes, and justified uncertainty. Policy controls test premature disclosure, omitted responses, and alternative paths. Privacy checks, a visibility review, and clean resets complete qualification, and any change creates a new case version.

\subsection{Stage C: Executing and Evaluating Cases}
\label{sec:stage-c}
Each attempt starts from a fresh workspace with a fixed baseline and allowlisted access. The agent returns a patch, replacement files, or an answer with the required fields, and the host applies changes to an isolated copy for testing. A multi-turn attempt keeps its session state while the policy releases eligible artifacts, and every clarification, decision, and authorization is logged.

Evaluation first runs the deterministic checks, and a failed mandatory check means the attempt is not completed. Semantic claims go to two independently invoked large language model (LLM) judges that receive the same frozen criterion packet. A coverage judge assesses evidence sufficiency and coverage, and a contradiction judge searches for contradictions and unsupported statements. Each judge sees the candidate output, one atomic claim, its authorized evidence, and the acceptable alternatives, but not the other judge's verdict, and must cite evidence for a decisive verdict. A claim passes when both judges find it supported. Requiring both verdicts makes a pass depend on support and on the absence of error, and using judges from different model families reduces shared blind spots.

Let $\tau$ be an attempt and $\mathcal{M}(\tau)\subseteq\mathcal{A}$ the mandatory claims that apply to it, which for a multi-turn attempt include the claims of approved decisions and required stages. With $v_i(\tau,e_i)$ the verdict for claim $a_i$ given its evidence $e_i$, an attempt is completed if and only if
\begin{equation}
\operatorname{Solved}(\tau)\iff
\forall i\in\mathcal{M}(\tau),\quad v_i(\tau,e_i)=\mathrm{PASS}.
\label{eq:solved}
\end{equation}
Each result keeps the case version, the released artifacts, the submission, the checker outputs, the verdicts, and the full trace, following the documentation practices of Datasheets for Datasets and the Holistic Evaluation of Language Models (HELM)~\cite{datasheets,helm}.

%% file: section/experiment.tex
\section{Experiment and Analysis}
\label{sec:setup}\label{sec:findings}

\newcommand{\constructionfigure}{%
\begin{figure}[!t]
\centering\includegraphics[width=.88\textwidth]{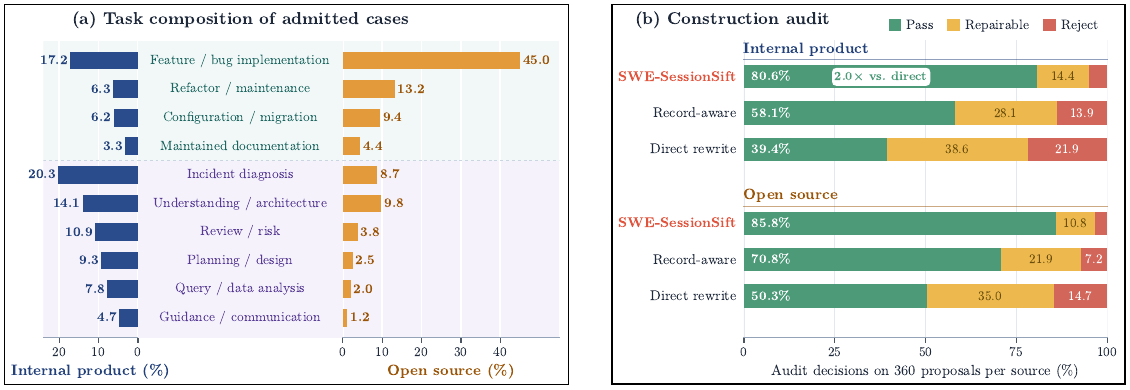}
\caption{(a) Composition of admitted cases by category, as a share of each source, with internal product cases to the left and open source cases to the right. The dashed line separates Modification from Analytical categories. (b) Construction audit on the same 360 proposals per source; labels give the pass rate.}
\label{fig:construction}
\end{figure}
}

\newcommand{\inventorytable}{%
\begin{wraptable}{R}{.54\textwidth}
\vspace{-0.8\baselineskip}
\captionsetup{font=footnotesize,skip=4pt}
\caption{SiftBench inventory. (a) Source sessions and constructed cases. (b) Admitted cases by category. Mod. and Anal. denote Modification and Analytical tasks.}
\label{tab:inventory}\centering\scriptsize
\renewcommand{\arraystretch}{1.06}\setlength{\tabcolsep}{2pt}
\centering\textbf{(a) Sessions and constructed cases}\par\smallskip
\begin{tabularx}{\linewidth}{@{}Xrrrr@{}}\toprule
Source & Sessions & Cases & Mod. & Anal.\\\midrule
Internal product & 2,184 & 1,224 & 404 & 820\\
DataClaw & 2,228 & 1,196 & 837 & 359\\
Pi-staging & 2,397 & 1,348 & 984 & 364\\
SWE-chat & 5,851 & 3,184 & 2,303 & 881\\
\midrule
Open source subtotal & 10,476 & 5,728 & 4,124 & 1,604\\
\textbf{All sources} & \textbf{12,660} & \textbf{6,952} & \textbf{4,528} & \textbf{2,424}\\
\bottomrule\end{tabularx}\par\smallskip
\begin{tabularx}{\linewidth}{@{}Xrrr@{}}\toprule
\shortstack[l]{Construction\\summary} & \shortstack{Internal\\product} & \shortstack{Open\\source} & All\\\midrule
Execution-ready cases & 1,187 & 5,526 & 6,713\\
Supporting sessions & 1,160 & 5,379 & 6,539\\
Task categories & 10 & 10 & 10\\
\bottomrule\end{tabularx}\par\medskip
\centering\textbf{(b) Task categories}\par\smallskip
\begin{tabularx}{\linewidth}{@{}Xrrr@{}}\toprule
Category & \shortstack{Internal\\product} & \shortstack{Open\\source} & All\\\midrule
\multicolumn{4}{l}{\textit{Modification tasks (4 categories)}}\\
Feature / bug implementation & 211 & 2,580 & 2,791\\
Refactor / maintenance & 77 & 754 & 831\\
Configuration / migration & 76 & 540 & 616\\
Maintained documentation & 40 & 250 & 290\\
\midrule
\multicolumn{4}{l}{\textit{Analytical tasks (6 categories)}}\\
Incident diagnosis & 248 & 501 & 749\\
Understanding / architecture & 172 & 562 & 734\\
Review / risk & 133 & 215 & 348\\
Planning / design & 114 & 144 & 258\\
Query / data analysis & 95 & 114 & 209\\
Guidance / communication & 58 & 68 & 126\\
\midrule
\textbf{All categories} & \textbf{1,224} & \textbf{5,728} & \textbf{6,952}\\
\bottomrule\end{tabularx}
\vspace{-0.4\baselineskip}
\end{wraptable}
}
\newcommand{\outcomestable}{%
\begin{table}[!b]
\caption{Completion (\%) at a 128k-token budget. $N$ is the number of cases per configuration. Mod. and Anal. denote Modification and Analytical tasks. Aggregate rows pool the four configurations. Source gap is internal product minus open source Analytical completion, in percentage points.}
\label{tab:outcomes}\centering\footnotesize
\renewcommand{\arraystretch}{1.14}\setlength{\tabcolsep}{2pt}
\begin{tabularx}{.99\textwidth}{X*{7}{>{\centering\arraybackslash}p{.087\textwidth}}}\toprule
& \multicolumn{3}{c}{\textbf{Internal product}} & \multicolumn{3}{c}{\textbf{Open source}} & \\
\cmidrule(lr){2-4}\cmidrule(lr){5-7}
\textbf{Agent / model} & Mod. & Anal. & All & Mod. & Anal. & All & \shortstack{\scriptsize\textbf{Source}\\\scriptsize\textbf{gap}\\\scriptsize Anal. (pp)}\\\midrule
\multicolumn{8}{c}{\textbf{Single-turn}}\\
$N$ (cases) & 83 & 168 & 251 & 650 & 250 & 900 & \\
Codex CLI / GPT-5.6-luna & 59.0 & 51.8 & 54.2 & 69.5 & 66.0 & 68.6 & -14.2\\
Codex CLI / GPT-6.1-sol & 68.7 & 63.7 & 65.3 & 79.1 & 78.0 & 78.8 & -14.3\\
Copilot CLI / GPT-6-astra & 74.7 & 69.6 & 71.3 & 84.3 & 84.4 & 84.3 & -14.8\\
Grok CLI / Grok 4.7 & 63.9 & 57.7 & 59.8 & 74.9 & 72.0 & 74.1 & -14.3\\
\rowcolor{blue!9}
\textbf{Aggregate} & \textbf{66.6} & \textbf{60.7} & \textbf{62.6} & \textbf{77.0} & \textbf{75.1} & \textbf{76.4} & \textbf{-14.4}\\
\midrule
\multicolumn{8}{c}{\textbf{Multi-turn}}\\
$N$ (cases) & 36 & 73 & 109 & 214 & 86 & 300 & \\
Codex CLI / GPT-5.6-luna & 41.7 & 32.9 & 35.8 & 64.0 & 54.7 & 61.3 & -21.8\\
Codex CLI / GPT-6.1-sol & 58.3 & 49.3 & 52.3 & 74.8 & 70.9 & 73.7 & -21.6\\
Copilot CLI / GPT-6-astra & 66.7 & 57.5 & 60.6 & 80.8 & 77.9 & 80.0 & -20.4\\
Grok CLI / Grok 4.7 & 50.0 & 41.1 & 44.0 & 69.2 & 62.8 & 67.3 & -21.7\\
\rowcolor{blue!9}
\textbf{Aggregate} & \textbf{54.2} & \textbf{45.2} & \textbf{48.2} & \textbf{72.2} & \textbf{66.6} & \textbf{70.6} & \textbf{-21.4}\\
\midrule
\multicolumn{8}{c}{\textbf{All natural tasks}}\\
$N$ (cases) & 119 & 241 & 360 & 864 & 336 & 1,200 & \\
Codex CLI / GPT-5.6-luna & 53.8 & 46.1 & 48.6 & 68.2 & 63.1 & 66.8 & -17.0\\
Codex CLI / GPT-6.1-sol & 65.5 & 59.3 & 61.4 & 78.0 & 76.2 & 77.5 & -16.9\\
Copilot CLI / GPT-6-astra & 72.3 & 66.0 & 68.1 & 83.4 & 82.7 & 83.2 & -16.8\\
Grok CLI / Grok 4.7 & 59.7 & 52.7 & 55.0 & 73.5 & 69.6 & 72.4 & -16.9\\
\rowcolor{blue!9}
\textbf{Aggregate} & \textbf{62.8} & \textbf{56.0} & \textbf{58.3} & \textbf{75.8} & \textbf{72.9} & \textbf{75.0} & \textbf{-16.9}\\
\bottomrule
\end{tabularx}
\end{table}
}

\newcommand{\errortable}{%
\begin{wraptable}{R}{.49\textwidth}
\vspace{-0.5\baselineskip}
\centering\scriptsize\setlength{\tabcolsep}{3pt}
\captionsetup{font=footnotesize,skip=4pt}
\caption{Incomplete Analytical runs over attempted runs, pooled over the four configurations, by source and interaction mode.}
\label{tab:error-profile}
\begin{tabularx}{\linewidth}{@{}Xrrrr@{}}
\toprule & \multicolumn{2}{c}{Internal product} & \multicolumn{2}{c}{Open source}\\
\cmidrule(lr){2-3}\cmidrule(lr){4-5}
Mode & Count & \% & Count & \%\\\midrule
Single-turn & 264/672 & 39.3 & 249/1,000 & 24.9\\
Multi-turn & 160/292 & 54.8 & 115/344 & 33.4\\
\midrule
All & 424/964 & 44.0 & 364/1,344 & 27.1\\
\bottomrule\end{tabularx}
\vspace{-0.4\baselineskip}
\end{wraptable}
}

\subsection{Research Questions and Setup}
We organize the evaluation around four research questions (RQs).
\begin{itemize}[leftmargin=3.2em,itemsep=1pt,topsep=3pt]
  \item[\textbf{RQ1}] What developer work does \framework{} preserve, and how reliable are the cases it builds?
  \item[\textbf{RQ2}] How well do agents complete the Modification and Analytical tasks that developers request?
  \item[\textbf{RQ3}] How does staged delivery of user information affect completion?
  \item[\textbf{RQ4}] What do incomplete Analytical answers miss?
\end{itemize}
Each RQ uses its own set of cases and its own counting unit, which we describe in turn.

\methodtopic{RQ1 setup} The unit of RQ1 is the source session. The construction corpus contains 2,184 internal product sessions, in which Microsoft developers worked with coding agents in 23 internal product repositories, and 10,476 open source sessions from the public collections DataClaw (2,228), Pi-staging (2,397), and SWE-chat (5,851). A session yields one or more \emph{cases}, each built for one developer request. A case is \emph{admitted} when it passes qualification (Section~\ref{sec:method}) and \emph{execution-ready} when its environment also runs end to end. The agent experiments below use execution-ready cases only. We report three construction measures: admission yield, the number of admitted cases per source session; end-to-end yield, the number of execution-ready cases per source session, as in Figure~\ref{fig:overview}; and session coverage, the share of sessions that contribute at least one case. To measure case quality, we also audit the same set of construction proposals under \framework{} and two simpler constructors, as described in RQ1.

\methodtopic{RQ2 setup} Before any agent ran, we drew a \emph{natural cohort} by simple random sampling without replacement from the execution-ready cases: 360 internal product cases and 1,200 open source cases, 1,560 in total. Random sampling keeps the task mix of each source, including its share of Analytical tasks and of multi-turn cases. We evaluate four agent configurations, each pairing a command-line interface (CLI) harness with a model: Codex CLI with GPT-6.1-sol, Codex CLI with GPT-5.6-luna, Copilot CLI with GPT-6-astra, and Grok CLI with Grok 4.7. All configurations receive the same inputs, permissions, acceptance criteria, and a 128k-token budget. Each configuration runs inside the case workspace and receives the case query as its first message. In a multi-turn case, the user policy answers the agent's messages and releases information when the agent asks for it. The run ends when the agent submits its patch or answer, or when the budget is exhausted. A \emph{run} is one attempt by one configuration on one case. Each configuration attempts every case once, which gives 1,440 internal product runs and 4,800 open source runs. A run is \emph{completed} when every applicable mandatory claim passes. Completion rates divide completed runs by attempted runs. Aggregate rates pool the four configurations, so every run has equal weight.

\methodtopic{RQ3 setup} In the natural cohort, single-turn and multi-turn cases are different tasks, so their completion rates mix the effect of task content with that of interaction. RQ3 therefore uses a separate \emph{paired cohort} of task families. A \emph{task family} groups the cases derived from one developer request. For a family in this cohort, \framework{} builds two \emph{views}. The single-turn view states every requirement in the initial query. The multi-turn view states the initial request and releases the remaining requirements through the user policy, at the points where they arrived in the original session. Both views share the same goals, evidence, and acceptance criteria, so they differ only in when information reaches the agent. We include only families whose requirements can be stated upfront without revealing the solution. The paired cohort contains 180 internal product and 300 open source families, 480 in total, and does not overlap with the natural cohort. A \emph{pair} is one family attempted by one configuration in both views. Four configurations give 720 internal product pairs and 1,200 open source pairs, or 3,840 runs. For each pair, we record whether the agent completes both views, only one of them, or neither.

\methodtopic{RQ4 setup} RQ4 examines the Analytical runs of the natural cohort that are not completed. For each such run, the Ground Truth Card of its case shows which mandatory claims failed. This links the completion rates of RQ2 and RQ3 to the specific evidence and conditions that the answers omitted.

\methodtopic{Judging} All RQs apply the acceptance procedure of Section~\ref{sec:stage-c}. Deterministic checks run first, and semantic claims go to the two-judge protocol, with GPT-5.4 as the coverage judge and Gemini-3.8 Flash as the contradiction judge. To validate the judges, two annotators independently labeled 430 claims from 200 Analytical runs, stratified by source, category, interaction mode, and configuration, and resolved disagreements through adjudication. The annotators agree with each other at Cohen's $\kappa=0.80$ on claims and $0.86$ on runs. Against the adjudicated labels, the final judge verdicts agree on 90.7\% of claims over the three labels supported, contradicted, and undecidable ($\kappa=0.78$) and 89.0\% of runs ($\kappa=0.78$). Of the 309 claims the judges pass, 6 (1.9\%) lack human support. The judges are slightly conservative: they mark 16 runs incomplete that the annotators accept and 6 runs complete that the annotators reject. Human labels preserve the ranking of the four configurations.

\subsection{RQ1: What Work Is Preserved, and How Reliably?}
\constructionfigure
\inventorytable
Table~\ref{tab:inventory} summarizes \bench{}, the benchmark that \framework{} builds, and traces the four source collections to its admitted cases. \framework{} admits 1,224 internal product and 5,728 open source cases, of which 1,187 and 5,526 are execution-ready. Nearly all admitted cases run end to end, 97.0\% of internal product and 96.5\% of open source cases, because qualification already exercises each environment and checker. Admission yield is 56.0\% and 54.7\% cases per session, and 53.1\% and 51.3\% of sessions contribute at least one case. With 6,713 execution-ready cases from 12,660 sessions, \framework{} has the highest end-to-end yield in Figure~\ref{fig:overview}, and it is the only pipeline there that covers both task types and both interaction modes.

Table~\ref{tab:inventory}b groups the cases into ten categories. The four Modification categories add or fix behavior, restructure code without changing behavior, change configuration or migrate between versions and systems, and update maintained documentation. The six Analytical categories explain a failure from runtime evidence, explain how code works and how components relate, assess a change or design for defects and risks, propose a plan or design under constraints, compute an answer from data or logs, and advise developers or draft explanations for others. Internal product sessions change what the benchmark measures. Analytical tasks make up 820 of 1,224 internal product cases (67.0\%) and 1,604 of 5,728 open source cases (28.0\%). Incident diagnosis alone accounts for 20.3\% of internal product cases, while feature and bug implementation accounts for 45.0\% of open source cases (Figure~\ref{fig:construction}a). Internal product cases also spread more evenly over the ten categories. Their effective category count, the exponentiated Shannon entropy of the category distribution, is 8.72, compared with 5.89 for open source cases.

The construction audit compares three constructors on the same 360 proposals per source, sampled before qualification (Figure~\ref{fig:construction}b). Direct rewriting turns a session into a task. Record-aware construction adds repository context. \framework{} adds the requirement ledger, grounded acceptance criteria, and qualification. The audit checks five properties of each proposal. Intent asks whether the query matches what the developer wanted. Acceptance criteria asks whether every claim is grounded in evidence. Inputs asks whether the case provides the artifacts the task needs. Interaction asks whether information is released at the right point. Leakage asks whether the query or the visible artifacts reveal the solution. GPT-5.4 and Gemini-3.8 Flash independently judge each proposal for intent, acceptance criteria, inputs, interaction, and answer leakage without knowing which constructor produced it, and a frozen rule assigns pass, repairable, or reject. \framework{} passes 80.6\% of internal product proposals, compared with 58.1\% for record-aware construction and 39.4\% for direct rewriting. The open source pass rates are 85.8\%, 70.8\%, and 50.3\%. A human audit of 160 of these proposals confirms the ordering. Two annotators agree at quadratic weighted $\kappa=0.81$, the judges match their adjudicated labels on 82.5\% of proposals (weighted $\kappa=0.73$), and the human pass rates are 80.8\%, 59.3\%, and 37.0\% on internal product proposals and 84.6\%, 70.4\%, and 51.9\% on open source proposals.

\finding{Finding 1.}{\framework{} yields about one execution-ready case for every two sessions. Internal product sessions shift the benchmark toward Analytical work, which makes up two thirds of internal product cases. Grounded requirements and qualification double the audit pass rate of direct rewriting on internal product sessions.}

\subsection{RQ2: How Do Agents Perform on Modification and Analytical Tasks?}
\begin{wrapfigure}[14]{R}{.41\textwidth}
\vspace{-0.6\baselineskip}
\centering\includegraphics[width=\linewidth]{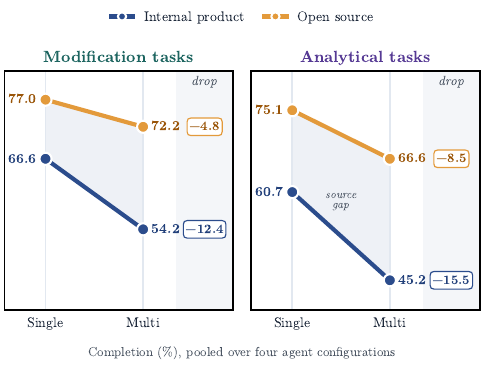}
\captionsetup{font=footnotesize,skip=4pt}
\caption{Completion by task type, interaction mode, and source, pooled over the four agent configurations. Boxed labels give the drop from single-turn to multi-turn cases.}
\label{fig:outcomes}
\vspace{-0.6\baselineskip}
\end{wrapfigure}
Table~\ref{tab:outcomes} reports completion by configuration, source, and interaction mode. On internal product tasks, the agents complete 299 of 476 Modification runs (62.8\%) and 540 of 964 Analytical runs (56.0\%). On open source tasks, they complete 2,619 of 3,456 Modification runs (75.8\%) and 980 of 1,344 Analytical runs (72.9\%). Analytical tasks trail Modification tasks by 6.8 percentage points (pp) on internal product tasks and by 2.9 pp on open source tasks, and all four configurations show this ordering in both sources. Figure~\ref{fig:outcomes} shows that internal product tasks are harder in every combination of task type and interaction mode.
\outcomestable

The configurations also differ in completion. On internal product Analytical tasks, completion ranges from 46.1\% for Codex CLI with GPT-5.6-luna to 66.0\% for Copilot CLI with GPT-6-astra, with GPT-6.1-sol at 59.3\% and Grok 4.7 at 52.7\%. On open source Analytical tasks, the range is 63.1\% to 82.7\%, with the same ranking. Pooled over the configurations, internal product Analytical tasks are completed at 56.0\%, 16.9 pp below the 72.9\% of open source Analytical tasks.

\finding{Finding 2.}{Analytical tasks are harder than Modification tasks for every configuration. Internal product Analytical tasks are completed about 17 pp less often than open source ones.}

\subsection{RQ3: How Does Interaction Affect Completion?}
In the natural cohort, internal product completion is 62.6\% for single-turn and 48.2\% for multi-turn cases, and open source completion is 76.4\% and 70.6\%. These cases differ in content as well as presentation. Internal product multi-turn cases have a median of eight mandatory requirements, compared with five for single-turn cases. In 56.0\% of them, the answer must link a specific event, such as one unprocessed message, to the code path, log entries, and runtime records that show what happened to it, compared with 29.1\% of single-turn cases.

\begin{figure}[!t]
\centering\includegraphics[width=.9\textwidth]{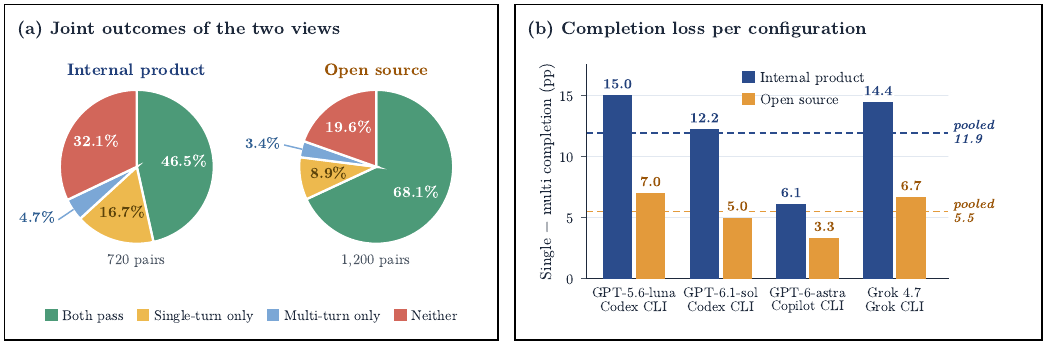}
\caption{Same-family comparisons. (a) Joint outcomes of the single-turn and multi-turn views of each pair, pooled over the four configurations. (b) Single-turn minus multi-turn completion for each configuration, in percentage points; dashed lines give the pooled loss for each source.}
\label{fig:interaction}
\end{figure}

The paired cohort removes this difference. On internal product tasks, completion falls from 455 of 720 pairs (63.2\%) in the single-turn view to 369 of 720 (51.3\%) in the multi-turn view. On open source tasks, it falls from 924 of 1,200 (77.0\%) to 858 of 1,200 (71.5\%). The paired gaps are 11.9 and 5.5 pp (Figure~\ref{fig:interaction}). Of the 720 internal product pairs, 335 succeed in both views, 120 only in the single-turn view, 34 only in the multi-turn view, and 231 in neither. The open source counts are 817, 107, 41, and 235. Among the pairs that succeed in at least one view, 24.5\% (120 of 489) succeed only when all information is given upfront on internal product tasks, compared with 11.1\% (107 of 965) on open source tasks. In the multi-turn view, the agent must ask for the information it lacks, keep earlier constraints, integrate evidence released later, and follow decisions that arrive during the attempt. The paired gap measures all of these together.

The effect holds for every configuration. Internal product losses range from 6.1 pp for Copilot CLI with GPT-6-astra to 15.0 pp for Codex CLI with GPT-5.6-luna, with GPT-6.1-sol at 12.2 pp and Grok 4.7 at 14.4 pp. Open source losses range from 3.3 to 7.0 pp, and each configuration loses more on internal product tasks.

\WFclear
\finding{Finding 3.}{With goals, evidence, and acceptance criteria held fixed, staged delivery of user information lowers completion for every configuration. The loss is about twice as large on internal product tasks as on open source tasks.}

\subsection{RQ4: What Do Incomplete Analytical Answers Miss?}
\errortable
Across the four configurations, 424 of 964 internal product Analytical runs and 364 of 1,344 open source Analytical runs are incomplete (Table~\ref{tab:error-profile}). On internal product tasks, the incomplete share rises from 39.3\% in single-turn to 54.8\% in multi-turn execution. On open source tasks, it rises from 24.9\% to 33.4\%. The failed claims in their Ground Truth Cards fall into three kinds.

\methodtopic{Decision-critical relationships}
An architecture explanation must connect local components to the shared clients, dependencies, and resource boundaries that decide the question. Listing the components and citing their definitions answers only part of the request, and the claims that check coupling or isolation then fail.

\methodtopic{Incident evidence}
In Example 2, a repository path describes how a message could be processed, while message identifiers and correlated observations show which stages this message reached. A diagnosis must keep these scopes apart and name the next discriminating evidence when alternatives remain open.

\methodtopic{Authorization}
A plan that changes production data can require a mutation-free dry run, an impact estimate, and rollback evidence before approval. A service-isolation recommendation can require a check of shared processes and resources. An answer that recommends the change without these steps fails the corresponding claims, however sound its technical analysis. Internal product sessions supply these organizational and runtime conditions.

The 540 internal product and 980 open source Analytical runs that complete show that these criteria are attainable. A complete answer supports its claims, covers the relationships that matter, states uncertainty where the evidence calls for it, and names an authorized next action.

\finding{Finding 4.}{Incomplete Analytical answers usually consist of supported facts but miss the dependency, the incident evidence, or the authorization that the developer's decision requires.}
\FloatBarrier

%% file: section/lessons.tex
\section{Lessons Learned}
\label{sec:lessons}
We group the lessons into what they imply for evaluating agents and for building evaluation cases from developer sessions.

\methodtopic{Evaluate agents on the work developers actually request}
Two thirds of the internal product cases are Analytical tasks, and incident diagnosis is the largest single category. A team that judges agents only by patch tests leaves most of this work unmeasured. For Analytical tasks, a useful acceptance rule checks each required claim against evidence, including the relationships and conditions on which the developer's decision depends (Finding~4).

\methodtopic{Use open source results to rank agents, and internal cases to estimate completion}
All four configurations keep the same ranking on internal product and open source tasks, so open source benchmarks remain a reasonable tool for choosing among agents. Their completion rates, however, are about 17 pp higher on Analytical tasks than on internal product tasks. A team that wants to know how often an agent will succeed on its own work needs cases built from its own repositories, services, and access rules.

\methodtopic{Preserve when information becomes available}
Staged delivery alone lowers completion by 11.9 pp on internal product tasks. An evaluation that front-loads every detail therefore overstates completion on interactive work. Recording the turn at which each requirement appeared costs little during construction, and it lets the same case be run in one turn or several.

\methodtopic{Plan for environment reconstruction as the main construction cost}
Rebuilding environments was often harder than writing the task itself. Many repositories depend on complex build setups, internal services, and specific data states, and bringing one up for a single case could take longer than recovering the request and its acceptance criteria. Automating this step with RepoLaunch~\cite{repolaunch}, which resolves dependencies, builds the repository, and runs its tests, made construction at scale feasible. For internal services that cannot be started outside production, structural replay with mock services was the practical option, and fidelity records keep track of what was reproduced.

\methodtopic{Separate developer requirements from conversational noise}
Internal sessions contain discussions unrelated to the task and long stretches in which the model explains its reasoning to the developer. Such content blurs where one request ends and the next begins and hides the signals that mark a new stage in a multi-turn task. Recording only developer requirements and decisions in the requirement ledger, each with the turn at which it first appeared, gave every later step a clean and compact input.

\methodtopic{Settle privacy and sharing rules before collection}
Collecting developer sessions inside a company raises privacy and compliance questions that are much harder to resolve after the fact. We collected only content related to the target repository, with developer consent and under internal data-handling policies. Deciding this scope early kept the internal cases usable for evaluation and made it clear from the start which portion of \bench{} could be released.

\methodtopic{Invest in grounding and qualification}
Sessions are plentiful, and about one in two becomes an execution-ready case. Case quality, however, depends on the construction steps. Directly rewriting sessions passes the construction audit for 39.4\% of internal product proposals, and grounding requirements and qualifying checkers and user policies raises the pass rate to 80.6\%.

%% file: section/related-work.tex
\section{Related Work}
\label{sec:related}
\methodtopic{Benchmarks for software agents}
Code generation benchmarks pair specifications with tests, from HumanEval and Mostly Basic Programming Problems (MBPP) to LiveCodeBench, BigCodeBench, and CodeXGLUE~\cite{humaneval,mbpp,livecode,bigcode,codexglue}. RepoBench and CrossCodeEval add repository context~\cite{repobench,crosscode}. SWE-bench pairs GitHub issues with tests at repository scale~\cite{swebench}, and SWE-Bench Pro, SWE-bench Multimodal, SWE-smith, and SWE-Lancer extend this setting to long-horizon, visual, synthesized, and freelance tasks~\cite{swepro,swemultimodal,swesmith,swelancer}. Change2Task converts merged pull requests into verified tasks on maintained revisions~\cite{change2task}. WitnessGym constructs bug-validation tasks by injecting bugs into real projects and retaining cases with executable witnesses~\cite{witnessgym}. SQBench scores task outputs in production-oriented workflows~\cite{sqbench}. For Analytical tasks, InfiBench, SWE-QA, SWE-QA-Pro, and RepoProbe evaluate code question answering~\cite{infibench,sweqa,sweqapro,repoprobe}, ReviewBench evaluates code review~\cite{reviewbench}, and ORCA-bench evaluates oncall root cause analysis~\cite{orca}. \framework{} brings these task types into one construction process and adds industrial sources and multi-turn presentation (Table~\ref{tab:related}).

\methodtopic{Tasks from real usage}
SWE-chat collects coding agent sessions from open source developers~\cite{swechat}. SWE-Together replays such sessions with a reactive simulated user~\cite{swetogether}, RealClawBench reconstructs environments from an internal OpenClaw deployment~\cite{realclaw}, and CodeAssistBench builds multi-turn assistance tasks from GitHub issues~\cite{cab}. In industry, CursorBench draws tasks from production editor sessions~\cite{composer2}, Tencent WorkBuddy Bench derives tasks from real commits and business scenarios~\cite{workbuddy}, and BTS-AgentBench converts operational telemetry into tool-use tasks~\cite{btsagentbench}. \framework{} differs in two ways. It derives evidence-grounded acceptance criteria for Analytical tasks as well as Modification tasks, and it records when each piece of user information became available so the same task can be presented in one turn or several.

\methodtopic{Interaction and judging}
\begingroup\widowpenalty=10000
Studies of multi-turn use show that models lose track of incrementally specified requests~\cite{getlost}. The $\tau$-bench family and ToolSandbox couple user dialogue with tools and policies~\cite{taubench,tau2,toolsandbox}, and feedback-driven methods such as Reflexion and Self-Refine revise earlier attempts~\cite{reflexion,selfrefine,selfcorrect}. Agent frameworks such as ReAct, SWE-agent, OpenHands, and Agentless, and interactive benchmarks such as AgentBench, AgentBoard, WebArena, WorkArena, and OSWorld, model the actions an agent takes~\cite{react,sweagent,openhands,agentless,agentbench,agentboard,webarena,workarena,osworld}. TopoEdge grounds network configuration generation and repair in topology and executable validation~\cite{topoedge}. \framework{} also models the user turns that add requirements and decisions. For judging, G-Eval and Prometheus apply explicit criteria~\cite{geval,prometheus}, MT-Bench, JudgeBench, and LLMBar study judge reliability~\cite{mtbench,judgebench,llmbar}, and FActScore, ALCE, and SelfCheckGPT check factual support~\cite{factscore,alce,selfcheck}. Gorinova et al.\ argue that agent benchmarks should separate the model from its harness and accept valid alternatives~\cite{misaligned}. \framework{} reports each configuration separately, records acceptable alternatives in every claim, and checks that supported statements also cover the relationships a decision depends on.\par
\endgroup

%% file: section/conclusion.tex
\section{Conclusion and Outlook}
Developers rely on software agents for decisions as well as for code changes. \framework{} turns historical developer--agent sessions into executable cases that preserve the developer's intent, the timing of user information, and evidence-grounded acceptance criteria. From 2,184 internal product sessions and 10,476 open source sessions, it builds \bench{}, with 6,952 admitted cases in ten categories. Analytical tasks make up two thirds of the internal product cases. Four agent configurations complete 56.0\% of internal product Analytical runs, about 17 pp below the open source rate, and staged delivery of user information lowers completion for every configuration.

Looking ahead, we plan to refresh \bench{} continuously from new sessions so that it tracks how developers use agents over time, and to apply \framework{} to sessions from other organizations. The Ground Truth Cards also record which evidence an incomplete answer missed. We plan to use this signal to study how agents gather evidence and to help them ask for the information a decision requires.